\documentclass[twocolumn,preprintnumbers,superscriptaddress,showkeys]{revtex4}
\usepackage{amsmath,amsfonts,amssymb,amscd,amsxtra,amsthm}
\usepackage{graphicx}
\usepackage{epstopdf}
\usepackage{bm}
\usepackage{feynmp}
\usepackage{feynmp-auto}
\usepackage{amsmath,amsfonts,amssymb,amscd,amsxtra,amsthm}
\usepackage{orcidlink}
\usepackage{stackengine}
\usepackage{subcaption}
\usepackage{tikz-feynman}
\usepackage{pgfplots}
\usepgflibrary{plotmarks}
\usepackage{slashed}
\newcommand{\C}{{}^{12}\mathrm{C}}
\begin{document}
\preprint{PKNU-NuHaTh-2026}
\title{Explicit $\Delta(1232)$ excitation in inclusive electron-$^{12}$C scattering}
%---------------------------------------------------------
\author{Seung-il Nam\,\orcidlink{0000-0001-9603-9775}}
\affiliation{Department of Physics, Pukyong National University (PKNU), Busan 48513, Korea}
%---------------------------------------------------------
\author{Chang Ho Hyun\,\orcidlink{0000-0003-1697-1648}}
\affiliation{Department of Physics Education, Daegu University, Gyeongsan 38453, Korea}
%---------------------------------------------------------
\author{Hana Gil\,\orcidlink{0000-0001-8720-6113}}
\affiliation{Department of Physics Education, Daegu University, Gyeongsan 38453, Korea}
%---------------------------------------------------------
\author{K.~S.~Kim\,\orcidlink{0009-0002-5152-8879}}
\email[Corresponding author: ]{kyungsik@kau.ac.kr}
\affiliation{School of Liberal Arts and Science, Korea Aerospace University, Goyang 10540, Korea}
%---------------------------------------------------------
\date{\today}
%---------------------------------------------------------
\begin{abstract}
We study inclusive electron scattering on $\C$ from the quasielastic (QE) peak through the $\Delta(1232)$ region, treating the resonance as an explicit excitation channel, $\gamma^*N\to\Delta\to\pi N$, rather than as a renormalization of the nucleon form factors. Both channels are folded with the same single-particle momentum distributions from the Korea-IBS-Daegu-SKKU energy density functional and are normalization-tested in the free-nucleon limit, reproducing the Rosenbluth cross section to a relative $3\times10^{-5}$ and the photoabsorption peak implied by the adopted photocouplings to within $0.1\%$. With the $\gamma^*N\Delta$ vertex constrained by magnetic-dipole dominance, the resonance normalization reproduces the free photocouplings to within $6\%$ and is fixed at its free-space value. With no adjustment of any overall normalization, the one-body baseline accounts for $86$--$97\%$ of the measured cross section at the QE maximum at four kinematics with $E\simeq2$~GeV. Two deficits remain: in the dip region ($\omega\simeq0.25$--$0.40$~GeV) the calculation lies $29$--$44\%$ below the data, and in the resonance region the free-space $N\to\Delta$ transition form factor accounts for only $55$--$66\%$ of the effective resonance strength inferred within the one-body framework ($61$--$71\%$ if the motion of the struck nucleon is kept). Both are of the size expected from two-body currents and nonresonant pion production, which the baseline does not contain.
\end{abstract}
%---------------------------------------------------------
\maketitle

%------------------------------------------------------------
%  Introduction
%------------------------------------------------------------
\textit{Introduction.}---Inclusive electron scattering is the cleanest benchmark for the nuclear electroweak response that enters the analysis of accelerator-neutrino experiments~\cite{Benhar:2008zz,Alvarez-Ruso:2018,Rocco:2016}. At beam energies of a few GeV and momentum transfers $|\mathbf q|\simeq0.5$--$0.8$~GeV, the $\C$ cross section consists of a quasielastic (QE) peak, a dip, and a broad $\Delta(1232)$ bump. In the QE region~\cite{Kim:2007}, the final-state interaction (FSI) causes a violation of $y$ scaling at low energies, but the scaling improves at large four-momentum transfer. Superscaling analyses have established that the longitudinal QE response scales, whereas the transverse one carries excess strength~\cite{Donnelly:1998xg,Donnelly:1999sw,Maieron:2001it,Carlson:2002}. This ``transverse enhancement''~\cite{Bodek:2011} is produced by two-particle--two-hole (2p2h) meson-exchange currents (MEC)~\cite{VanOrden:1981,DePace:2003,Megias:2016fjk} and by resonance excitation, and disentangling the two requires a $\Delta$ contribution whose strength is \emph{not} adjusted to the inclusive data. In the exclusive $(e,e'p)$ reaction, the $\Delta$ was found to contribute $10$--$15\%$ for knockout of an $s$-shell proton from $^{40}$Ca at an energy transfer of $250$~MeV~\cite{Kim:2002}.

A phenomenological shortcut can absorb $\Delta$ effects into modified Dirac and Pauli form factors of the struck nucleon. Such a prescription obscures the relevant physics: the $\Delta$ populates $\pi N+(A-1)$ rather than $N+(A-1)$ final states, its strength follows the $N\to\Delta$ transition form factors, and its multipole content differs from that of the elastic current. Here we instead treat $\gamma^*N\to\Delta\to\pi N$ as a separate channel with (i) a current-conserving elementary vertex with explicit multipole content, evaluated as a covariant trace with no reduction; (ii) an overall normalization fixed by the free photocouplings and verified against the free photoabsorption cross section; and (iii) nuclear input---single-particle momentum distributions from the Korea-IBS-Daegu-SKKU (KIDS) energy density functional~\cite{Gil:2017KIDS,Gil:2018KIDS,Gil:2021KIDS}---identical to that of the QE channel. Because no multiplicative strength is fitted to either channel, the comparison with data measures directly how much strength the one-body picture is missing, and where. The objective of this work is not to provide a comprehensive description of all nuclear reaction mechanisms, but to establish an independently normalization-tested one-body baseline. Within this framework, the strength that cannot be accounted for by quasielastic scattering and free-space resonant $\Delta$ excitation can be quantitatively identified without introducing arbitrary multiplicative normalization factors. Treating the $\Delta$ as a separate reaction channel is not new in itself; what distinguishes the present analysis from existing descriptions of the QE, dip and $\Delta$ regions~\cite{Megias:2016fjk} is the combination of a consistent KIDS nuclear input for both channels, an independent free-space normalization of each, and the quantification of the missing strength and of its sensitivity to the model assumptions. In the present work the Coulomb distortion of the electron by the target nucleus can be neglected, because $\C$ is a sufficiently light target at beam energies of a few GeV.

%------------------------------------------------------------
%  Formalism
%------------------------------------------------------------
\textit{Formalism.}---In the one-photon-exchange approximation, with $q^\mu=k^\mu-k'^\mu=(\omega,\mathbf q)$ and $Q^2=-q^2$,
\begin{align}
\frac{d^2\sigma}{dE'd\Omega_e}&=\frac{\alpha^2}{Q^4}\frac{E'}{E}L_{\mu\nu}W^{\mu\nu}
=\sigma_M\left[v_LR_L+v_TR_T\right],
\label{eq:xsec}
\end{align}
where $\sigma_M=\alpha^2\cos^2(\theta_e/2)/[4E^2\sin^4(\theta_e/2)]$, $v_L=(Q^2/\mathbf q^2)^2$, $v_T=Q^2/(2\mathbf q^2)+\tan^2(\theta_e/2)$, and, for $\mathbf q\parallel\hat z$ and a conserved current, $R_L=W^{00}$ and $R_T=W^{11}+W^{22}$. The hadronic tensor is decomposed as
\begin{equation}
W^{\mu\nu}=W^{\mu\nu}_{\rm QE}+W^{\mu\nu}_\Delta+W^{\mu\nu}_{\rm int}.
\label{eq:decomp}
\end{equation}
The interference tensor $W_{\rm int}$ is nonzero only if final-state interactions or pion absorption couple the $N+(A-1)$ and $\pi N+(A-1)$ topologies; since this coupled-channel dynamics is not treated microscopically, we adopt the incoherent-channel baseline $W_{\rm int}=0$, as in standard separated-response analyses~\cite{Benhar:2008zz,Megias:2016fjk}.

Both channels are embedded in the impulse approximation with the same KIDS single-particle momentum distributions and centroid removal energies,
\begin{equation}
W^{\mu\nu}_X=\!\int\! d^3p\,dE_m\,S_A(\mathbf p,E_m)\,\mathcal D(\mathbf p')\,
\frac{w^{\mu\nu}_X(\bar p,\bar q)}{2E_{\mathbf p}}\,\rho_X(W^2),
\label{eq:IA}
\end{equation}
where $X={\rm QE},\Delta$, $S_A(\mathbf p,E_m)$ is the nuclear hole spectral function, $\mathcal D(\mathbf p')$ is the ejectile distortion factor accounting for final-state attenuation (defined below), $\rho_{\rm QE}=\delta(W^2-M_N^2)$, $\rho_\Delta=A_\Delta(W)$, $E_m$ is the missing energy, $\mathbf p'=\mathbf p+\mathbf q$, and $W^2=(E_{\mathbf p}-E_m+\omega)^2-\mathbf p'^2$, where $\mathbf p$ and $\mathbf p'$ denote the momenta of the initial and final nucleons. The initial nucleon is put on shell following de~Forest~\cite{deForest:1983}; the bars denote the corresponding four-momenta, $\bar p=(E_{\mathbf p},\mathbf p)$ with $E_{\mathbf p}=\sqrt{\mathbf p^2+M_N^2}$ and $\bar q=(\bar\omega,\mathbf q)$ with $\bar\omega=\omega-E_m$, so that $(\bar p+\bar q)^2=W^2$. In the fold the elementary responses are taken in their free-nucleon rest-frame form, $R^N_{L,T}$ at the measured $Q^2$ and $|\mathbf q|$ and $R^\Delta_{L,T}$ at the measured $Q^2$ and the invariant mass $W$; the motion and binding of the struck nucleon enter through $W$, the energy-conserving $\delta$ function, and the kinematical factors below. This factorized form is one choice of off-shell prescription~\cite{deForest:1983}; the sensitivity of the results to it is quantified below. Adopting an independent-particle representation of $S_A(\mathbf p,E_m)$ in terms of occupied orbitals $\alpha$ with occupancy $N_\alpha$, momentum distribution $n_\alpha(p)$, and centroid removal energy $\epsilon_\alpha$, carrying out the $E_m$ integration, and writing $R_X\equiv w_X/4M_N^2$ so that $R^N_L=(\mathbf q^2/Q^2)^2G_E^2/(1+\tau)$ and $R^N_T=2\tau G_M^2$ with $\tau=Q^2/4M_N^2$, Eq.~\eqref{eq:IA} becomes
\begin{align}
R^{\rm QE}_{L,T}&=\sum_\alpha N_\alpha\!\!\int\!\! d^3p\,n_\alpha(p)\,\mathcal D\,
\frac{M_N^2}{E_{\mathbf p}E_{\mathbf p'}}\,R^{N}_{L,T}\,\delta_\eta(x_\alpha),\nonumber\\
R^{\Delta}_{L,T}&=\sum_\alpha N_\alpha\!\!\int\!\! d^3p\,n_\alpha(p)\,\mathcal D\,
\frac{2M_N^2}{E_{\mathbf p}}\,R^{\Delta}_{L,T}(Q^2,W)\,A_\Delta(W),
\label{eq:fold}
\end{align}
with $x_\alpha=\omega+E_{\mathbf p}-\epsilon_\alpha-E_{\mathbf p'}$, $\epsilon_\alpha$ the binding energy of the orbital $\alpha$, and $\delta_\eta$ a normalized Gaussian of standard deviation $\eta$ representing the spreading of the single-particle strength. These phenomenological spreading widths are effective parameters, not to be identified with the spectroscopic widths of the individual orbitals, and are introduced only in the QE response, whereas the resonance channel incorporates the intrinsic decay width of the $\Delta$ through $A_\Delta$. In the QE line the ejectile momentum is in addition restricted to $|\mathbf p'|>p'_{\rm min}$ (Table~\ref{tab:par}). The different prefactors of the two lines have a purely kinematical origin: in the QE channel $\rho_{\rm QE}$ is a $\delta$ function in $W^2$, and converting it into the energy-conserving $\delta$ function in $\omega$ produces the Jacobian $1/2E_{\mathbf p'}$, whereas in the $\Delta$ channel $\rho_\Delta$ is a smooth density in $W^2$ and no such Jacobian appears. The resulting relative factor $2E_{\mathbf p'}$ ($2M_N$ in the static limit) is therefore fixed and is not an adjustable normalization. Both lines are verified in the free-nucleon limit: with $n_\alpha(p)\to\delta^{(3)}(\mathbf p)$ the first reproduces the elastic Rosenbluth cross section with a relative numerical error of $3\times10^{-5}$, and the second gives, as $Q^2\to0$ at $W=M_\Delta$, a transverse photoabsorption cross section of $0.3902$~mb against the $0.3899$~mb implied by the photocouplings of property (ii) below. The $\cos\theta_{pq}$ integration is done by Gauss--Legendre quadrature; a plain sum on a uniform grid overestimates it by $n/(n-1)$.

The single-particle momentum distributions $n_\alpha(p)$ are obtained from the KIDS0~\cite{Gil:2019KIDS} bound Dirac orbitals of $\C$ ($1s_{1/2}$ and $1p_{3/2}$, occupancies $2$ and $4$ per species) by the Fourier--Bessel transform
$F_l(p)=\sqrt{2/\pi}\int dr\,r\,j_l(pr)\,u(r)$, where $u=rR$ and $R$ is the radial wave function; the lower component is transformed in the same way with its own orbital angular momentum, and $n_\alpha(p)$ is given by the sum of the squared moduli of the upper and lower radial transforms (normalized to $\int d^3p\,n_\alpha(p)=1$). To connect the nonrelativistic KIDS energy density functional to the relativistic Dirac framework, the Dirac wave function is subjected to a nonunitary transformation incorporating the Darwin nonlocality, and eliminating the lower radial component yields a Schr\"odinger-like second-order differential equation (for explicit expressions, see Ref.~\cite{Kim:2021jkps}). These distributions and the corresponding binding energies $\epsilon_\alpha$ are the only nuclear-structure input of Eq.~\eqref{eq:fold}. The root-mean-square momenta, which set the Fermi broadening of both peaks, are $0.139$ and $0.178$~GeV for the proton $1s_{1/2}$ and $1p_{3/2}$ orbitals and $0.140$ and $0.179$~GeV for the neutron ones, and less than $4\%$ of the strength lies above $0.3$~GeV. The binding energies are $25.4$ and $11.9$~MeV (protons) and $28.1$ and $14.6$~MeV (neutrons); all of them are shifted by the common amount $\Delta E_{\rm rem}$ given in Table~\ref{tab:par}. The outgoing nucleon is a plane wave in the plane-wave impulse approximation (PWIA, $\mathcal D=1$); in the factorized distorted-wave impulse approximation (DWIA), $\mathcal D(\mathbf p')$ is the interior-norm ratio ($r\le6$~fm) of the distorted and free continuum Dirac waves, the distorted wave being the solution of the Dirac equation in the real KIDS0 scalar and vector potentials~\cite{Gil:2021KIDS,Gil:2022}, smoothed over $p'$ with a Gaussian of width $0.12$~GeV. The same factor multiplies both channels; for the $\Delta$ channel, where $\mathbf p'$ is the momentum of the $\pi N$ system, it is only a rough estimate of the distortion.

For the QE channel we use the Kelly parametrization of the nucleon Sachs form factors~\cite{Kelly:2004}. For the $\Delta$ we use the vector $\gamma^*N\Delta$ vertex~\cite{LlewellynSmith:1972,Paschos:2004,Hernandez:2007},
\begin{align}
\Gamma^{\alpha\mu}_{\gamma N\Delta}=\Big[&\frac{C_3^V}{M_N}(g^{\alpha\mu}\slashed{q}-q^\alpha\gamma^\mu)
+\frac{C_4^V}{M_N^2}(g^{\alpha\mu}q\!\cdot\! p_\Delta-q^\alpha p_\Delta^\mu)\nonumber\\
&+\frac{C_5^V}{M_N^2}(g^{\alpha\mu}q\!\cdot\! p-q^\alpha p^\mu)\Big]\gamma_5,
\label{eq:vertex}
\end{align}
which satisfies $q_\mu\Gamma^{\alpha\mu}_{\gamma N\Delta}=0$, with the magnetic-dipole-dominance (MDD) relations~\cite{DufnerTsai:1968,LlewellynSmith:1972,Paschos:2004}
\begin{align}
&C_4^V=-\frac{M_N}{M_\Delta}C_3^V,\qquad C_5^V=0,\nonumber\\
&C_3^V(Q^2)=\frac{C_3^V(0)}{\left(1+Q^2/M_{V\Delta}^2\right)^{2}\left(1+Q^2/4M_{V\Delta}^2\right)},
\label{eq:MDD}
\end{align}
i.e., the $N\to\Delta$ parametrization of Ref.~\cite{Paschos:2004}, whose free-nucleon vector mass is $M_{V\Delta}^2=0.71$~GeV$^2$. Reference~\cite{Paschos:2004} writes the first relation as $C_4^V=-(M_N/W)\,C_3^V$; we evaluate the ratio at $W=M_\Delta$.
Summing over the $\Delta$ spins with $\sum_s u_\alpha\bar u_\beta=-(\slashed{p}_\Delta+W)P^{3/2}_{\alpha\beta}$ gives
\begin{equation}
w^{\mu\nu}_\Delta=-\frac12{\rm Tr}\!\left[(\slashed{p}+M_N)\bar\Gamma^{\beta\nu}_{\gamma N\Delta}(\slashed{p}_\Delta+W)P^{3/2}_{\beta\alpha}(p_\Delta)\Gamma^{\alpha\mu}_{\gamma N\Delta}\right],
\label{eq:wDelta}
\end{equation}
where $p_\Delta=\bar p+\bar q$, $W^2=p_\Delta^2$, and
$P^{3/2}_{\alpha\beta}=g_{\alpha\beta}-\frac13\gamma_\alpha\gamma_\beta-\frac{1}{3W}(\gamma_\alpha p_{\Delta\beta}-\gamma_\beta p_{\Delta\alpha})-\frac{2}{3W^2}p_{\Delta\alpha}p_{\Delta\beta}$. The overall minus sign, inherited from $\bar u_\alpha u^\alpha=-2W$, makes $w^{00}_\Delta$ and $w^{11}_\Delta+w^{22}_\Delta$ positive. Equation~\eqref{eq:wDelta} is evaluated numerically for a nucleon at rest, $p=(M_N,\mathbf 0)$ and $q=(\omega_0,0,0,[\omega_0^2+Q^2]^{1/2})$ with $\omega_0=(W^2-M_N^2+Q^2)/2M_N$, which is the rest-frame form entering the factorized fold of Eq.~\eqref{eq:fold} (the moving-nucleon alternative is examined in the sensitivity analysis below), and tabulated on a $(Q^2,W)$ grid with $C_3^V$ factored out, so that no tensor reduction or multipole truncation beyond the MDD relations of Eq.~\eqref{eq:MDD} is made anywhere in the fold; we verified it against an explicit sum over Rarita--Schwinger spinors. The finite width enters through
\begin{equation}
A_\Delta(W)=\frac{1}{\pi}\frac{W\Gamma_\Delta(W)}{(W^2-M_\Delta^2)^2+W^2\Gamma_\Delta^2(W)},
\label{eq:spec}
\end{equation}
a spectral density in $W^2$, with the energy-dependent vacuum width $\Gamma_\Delta(W)=\Gamma^0_\Delta[k_\pi(W)/k_\pi(M_\Delta)]^3(M_\Delta/W)\{[\beta^2+k_\pi^2(M_\Delta)]/[\beta^2+k_\pi^2(W)]\}^2$, where $k_\pi$ is the $\pi N$ decay momentum, $\Gamma^0_\Delta=0.117$~GeV, and $\beta=0.30$~GeV. Below the $\pi N$ threshold, $W<M_N+m_\pi$, $\Gamma_\Delta(W)=0$ and hence $A_\Delta(W)=0$.

\begin{table*}[t]
\caption{Kinematic settings, data sources, and landmarks. $\omega_{\rm QE}$ and $\omega_\Delta$ are the free-nucleon positions ($W=M_N$ and $W=M_\Delta$ for a nucleon at rest), with $|\mathbf q|$ and $Q^2$ evaluated there; $T_N=\mathbf q_{\rm QE}^2/2M_N$ is the kinetic energy of the knocked-out nucleon at the QE peak. $f_L$ is the longitudinal fraction $v_LR_L/(v_LR_L+v_TR_T)$ of the calculated cross section, evaluated at the calculated QE and $\Delta$ maxima; for the $\Delta$ it is the folded quantity, to be distinguished from the elementary ratio $R_L^\Delta/R_T^\Delta$ quoted in property (i). Energies and momenta in GeV, $Q^2$ in GeV$^2$.}
\label{tab:kin}
\begin{ruledtabular}
\begin{tabular}{ccccccccccccc}
Panel & $E$ & $\theta_e$ [deg] & $\omega_{\rm QE}$ & $|\mathbf q_{\rm QE}|$ & $Q^2_{\rm QE}$ & $T_N$ & $\omega_\Delta$ & $|\mathbf q_\Delta|$ & $Q^2_\Delta$ & $f_L^{\rm QE}$ & $f_L^{\Delta}$ & Data\\
\hline
(a) & 1.93 & 16.0   & 0.142 & 0.536 & 0.267 & 0.153 & 0.457 & 0.655 & 0.220 & 0.53 & $4.9\times10^{-5}$ & \cite{Bagdasaryan:1988hp}\\
(b) & 2.02 & 15.022 & 0.138 & 0.528 & 0.260 & 0.149 & 0.455 & 0.650 & 0.216 & 0.54 & $4.9\times10^{-5}$ & \cite{Day:1993md}\\
(c) & 2.13 & 16.0   & 0.172 & 0.594 & 0.323 & 0.188 & 0.484 & 0.711 & 0.272 & 0.48 & $6.7\times10^{-5}$ & \cite{Bagdasaryan:1988hp}\\
(d) & 2.13 & 18.0   & 0.213 & 0.667 & 0.400 & 0.237 & 0.519 & 0.778 & 0.336 & 0.43 & $9.0\times10^{-5}$ & \cite{Bagdasaryan:1988hp}\\
\end{tabular}
\end{ruledtabular}
\end{table*}

\begin{table}[h!]
\caption{Input common to all four kinematics. $C_3^V(0)$, $\Gamma^0_\Delta$, $\beta$ and the nucleon form factors are fixed at their free-space values and are not fitted. $\eta_s$ and $\eta_p$ are the spreading widths of the $1s_{1/2}$ and $1p_{3/2}$ strength, $\Delta E_{\rm rem}$ a global shift of the single-particle energies, and $p'_{\rm min}$ a Pauli-blocking cutoff on the ejectile momentum in the QE channel; these are determined from the sub-threshold window ($W<M_N+m_\pi$), where the QE channel dominates. $M^2_{V\Delta}$ is then determined from the resonance window ($|W-M_\Delta|<60$~MeV). In both windows $W$ is the invariant mass reconstructed for a free nucleon at rest, $W^2=(M_N+\omega)^2-\mathbf q^2$, not the $W$ of the fold, which includes the motion of the struck nucleon. The PWIA column is the reference calculation; the DWIA one is given for comparison. Six independent starting points converge to each column below. $p'_{\rm min}$ is not determined by the data: any value below $50$~MeV gives the same $\chi^2$ to the quoted precision. The sub-threshold $\chi^2$ is that of the first-stage fit, in which the small leakage of the $\Delta$ channel into this window is evaluated with $M^2_{V\Delta}=1$~GeV$^2$. The quoted error on $M^2_{V\Delta}$ is the linear-propagation error of the fit multiplied by $\sqrt{\chi^2/{\rm dof}}$ of that fit, and is therefore not a statistical error in the usual sense; see the text for the error treatment and for the normalization uncertainty of the data.}
\label{tab:par}
\begin{ruledtabular}
\begin{tabular}{lcc}
Parameter & PWIA & DWIA\\
\hline
$C_3^V(0)$                      & 2.05 & 2.05\\
$\Gamma_\Delta^0$ [GeV]         & 0.117 & 0.117\\
$\beta$ [GeV]                   & 0.30 & 0.30\\
nucleon form factors            & Kelly~\cite{Kelly:2004} & Kelly~\cite{Kelly:2004}\\
\hline
$\eta_s$ [MeV]                  & 47.4 & 42.0\\
$\eta_p$ [MeV]                  & 36.0 & 26.1\\
$\Delta E_{\rm rem}$ [MeV]      & $+9.5$ & $+4.3$\\
$p'_{\rm min}$ [MeV]            & $<50$ & $<50$\\
$M^2_{V\Delta}$ [GeV$^2$]       & $1.136(45)$ & $1.267(50)$\\
\hline
$\chi^2$/point, sub-threshold (63 pts) & 7.7 & 29.2\\
$\chi^2$/point, resonance (27 pts)     & 4.0 & 3.5\\
\end{tabular}
\end{ruledtabular}
\end{table}

%------------------------------------------------------------
%  Properties of the Delta channel
%------------------------------------------------------------
\textit{Properties of the $\Delta$ channel.}---Four properties of Eqs.~\eqref{eq:vertex}--\eqref{eq:spec} control the nuclear results and fix the normalization of the resonance channel.

(i) \emph{Multipole content.} In the $\Delta$ rest frame the MDD relations of Eq.~\eqref{eq:MDD} imply, at $W=M_\Delta$ and for all $Q^2$,
\begin{equation}
A_{3/2}=\sqrt3\,A_{1/2},\qquad S_{1/2}=0,
\label{eq:M1}
\end{equation}
i.e., $E2/M1=C2/M1=0$. This agrees with the Jones--Scadron decomposition~\cite{Jones:1973qk}, in which the conditions $G_E^*=G_C^*=0$ fix $C_4^V$ and $C_5^V$ in terms of $C_3^V$. Numerical evaluation of Eq.~\eqref{eq:wDelta} gives $R_L^\Delta=0$ to machine precision at $W=M_\Delta$ for every $Q^2$; off the peak, $C_4^V/C_3^V\neq-M_N/W$ generates a small longitudinal admixture, $R_L^\Delta/R_T^\Delta\le0.15\%$ for $W\le1.38$~GeV at the $Q^2$ of Table~\ref{tab:kin}. After the nuclear fold the longitudinal fraction of the $\Delta$ cross section is $f_L^\Delta=(4.9$--$9.0)\times10^{-5}$ (Table~\ref{tab:kin}): at these kinematics the $\Delta$ channel is transverse for all practical purposes (in the factorized fold; $f_L^\Delta$ becomes $\simeq1\%$ when the motion of the struck nucleon is kept in the tensor, see below). The measured ratios $R_{EM}\simeq-2.5\%$ and $R_{SM}\simeq-(5$--$7)\%$~\cite{PDG:2024,Pascalutsa:2007} are percent-level corrections to this picture.

(ii) \emph{Normalization.} With $C_3^V(0)=2.05$~\cite{Paschos:2004} we obtain $A_{3/2}=-0.240$ and $A_{1/2}=-0.139$~GeV$^{-1/2}$ at $Q^2=0$ [defined as $A_\lambda=\sqrt{2\pi\alpha/K}\,\langle\Delta,\lambda|\bm\epsilon_+\!\cdot\!\mathbf J|N,\lambda-1\rangle/\sqrt{4M_NM_\Delta}$, $K=(M_\Delta^2-M_N^2)/2M_\Delta$], against the Particle Data Group (PDG) estimates $-0.255$ (range $-0.262$ to $-0.248$) and $-0.135$ (range $-0.142$ to $-0.129$)~GeV$^{-1/2}$~\cite{PDG:2024}; the deviations from the central estimates are $5.8\%$ and $2.7\%$, with $A_{1/2}$ inside the PDG range and $|A_{3/2}|$ $3\%$ below its lower edge. The corresponding resonant photoabsorption peak, $\sigma_T=2M_N(A_{1/2}^2+A_{3/2}^2)/(M_\Delta\Gamma^0_\Delta)=0.390$~mb, is within $8\%$ of the $0.422$~mb implied by the PDG central estimates, and is recovered by the full nuclear machinery of Eq.~\eqref{eq:fold} in the free-nucleon, $Q^2\to0$ limit to $0.1\%$. The $0.1\%$ measures the numerical consistency of the implementation with the adopted photocouplings, whereas the $8\%$ reflects the choice of these couplings. Thus the resonance channel carries the free $\gamma N\to\Delta$ normalization, without any nuclear renormalization.

(iii) \emph{Isospin.} The transition is isovector, $\langle\Delta^+|J^\mu|p\rangle=\langle\Delta^0|J^\mu|n\rangle$, so $W_\Delta$ scales with $A=Z+N$, whereas $W_{\rm QE}$ is proton dominated.

(iv) \emph{Line shape.} $A_\Delta$ peaks at $W=1.222$~GeV with a full width at half maximum (FWHM) of $106$~MeV and $\int dW^2A_\Delta=0.87$ between the $\pi N$ threshold and $W=2.2$~GeV. $A_\Delta$ is not rescaled to unit area: its height at $W=M_\Delta$ fixes the photoabsorption peak of property (ii), and its integral depends on the energy-dependent width and on the upper limit of integration. At fixed $(E,\theta_e)$, $dW^2/d\omega=2M_N+4E\sin^2(\theta_e/2)\simeq2.0$--$2.1$~GeV, which maps this FWHM onto $\Delta\omega_\Gamma\simeq0.13$~GeV.

\begin{figure*}[t]
\centering
\includegraphics[width=0.80\textwidth]{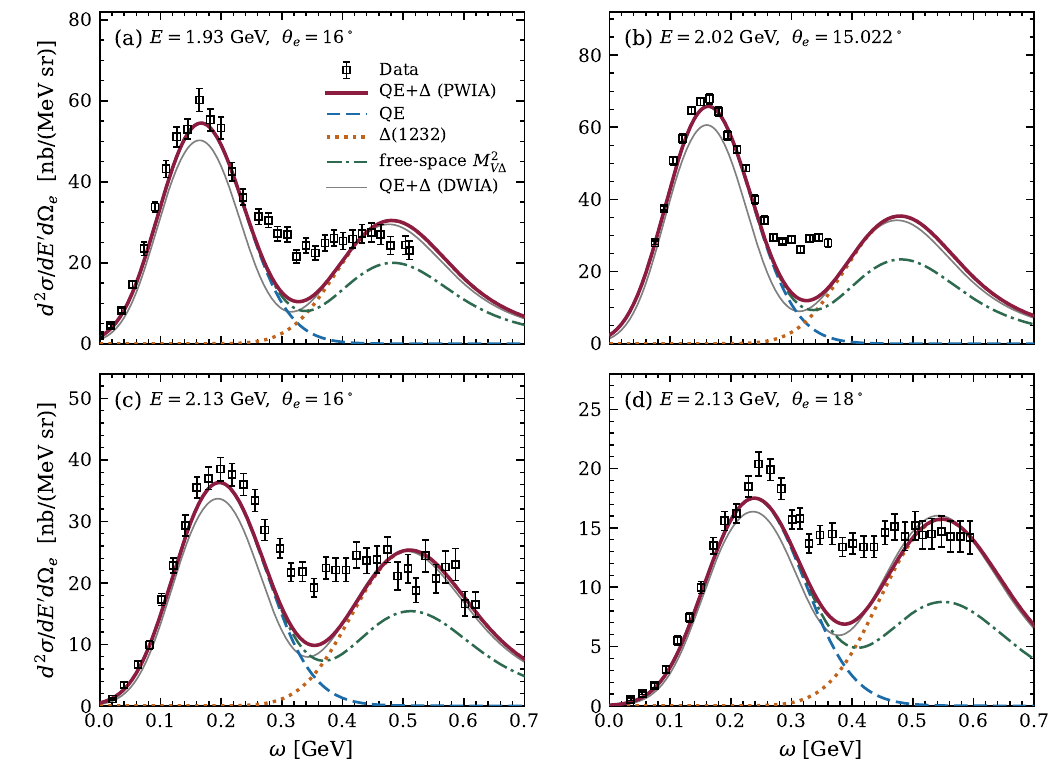}
\caption{Inclusive $\C(e,e')$ cross sections for the four kinematics of Table~\ref{tab:kin}. Open squares: data~\cite{Bagdasaryan:1988hp,Day:1993md}. The reference calculation is the PWIA: thick solid line, QE+$\Delta$ with the effective $M^2_{V\Delta}$ fitted in the resonance window; dashed, its QE part; dotted, its $\Delta(1232)$ part. The dash-dotted line is the same QE+$\Delta$ total with the $N\to\Delta$ transition form factor at its free-space value, $M^2_{V\Delta}=0.71$~GeV$^2$, i.e., the result with nothing adjusted in the resonance region; the gap between it and the data there is the resonance excess quantified in the text. Panel (b) has no data in the resonance region. The thin gray line is the corresponding factorized-DWIA total, shown for comparison. Note that the two fitting windows in Table~\ref{tab:par}---the sub-threshold window ($W<M_N+m_\pi$, corresponding to $\omega\lesssim0.28$, $0.28$, $0.31$ and $0.35$~GeV in panels (a)--(d)) and the resonance window ($|W-M_\Delta|<60$~MeV, $\omega\simeq0.39$--$0.53$, $0.38$--$0.53$, $0.41$--$0.56$ and $0.45$--$0.59$~GeV)---shift toward higher $\omega$ with increasing momentum transfer; the data between the two windows enter neither fit. The deficits in the dip and in the resonance region are several times larger than the difference between the PWIA and DWIA curves.}
\label{fig:xsec}
\end{figure*}

%------------------------------------------------------------
%  Results
%------------------------------------------------------------
\textit{Results.}---Figure~\ref{fig:xsec} compares the calculation with data for the four kinematics of Table~\ref{tab:kin}. The only panel-dependent inputs are $E$ and $\theta_e$; no parameter is readjusted between panels, and no overall normalization is applied to either channel. To guide the discussion below, our analysis proceeds in three steps: we first establish the PWIA as the consistent one-body reference by examining ejectile distortion, peak kinematics, transverse character, and the two-stage fitting procedure (Table~\ref{tab:par}); we then quantify the baseline agreement at the QE peak alongside the missing strengths in the dip and $\Delta$ regions; and finally we test the robustness of these deficits against alternative transition form factors, off-shell prescriptions, and line-shape variations.

\emph{The role of the ejectile distortion.} We quote the PWIA as the reference calculation because it is the one the data prefer: in the sub-threshold window the factorized DWIA gives $\chi^2$/point $29.2$ against $7.7$ (Table~\ref{tab:par}), and both minima were verified against six independent starting points. Scaling the distortion as $\mathcal D\to1+\lambda_{\rm FSI}(\mathcal D-1)$ and refitting the sub-threshold parameters at each $\lambda_{\rm FSI}$, $\chi^2$/point rises monotonically, $7.7$, $11.2$, $15.9$, $21.9$ and $29.2$ for $\lambda_{\rm FSI}=0$, $0.25$, $0.5$, $0.75$ and $1$, and a fit in which $\lambda_{\rm FSI}$ is left free between $0$ and $1$ returns to $\lambda_{\rm FSI}=0$. At the QE maximum the distortion lowers the cross section by only $6.5$--$8.0\%$, which sets the scale against which the deficits below should be read. This preference should not be read as evidence against final-state interaction. The one-body baseline already accounts for no more than $86$--$97\%$ of the QE maximum without any attenuation, so any further reduction must worsen the agreement for as long as the transverse strength supplied by two-body currents is absent from the calculation; the size of the inclusive final-state reduction and the size of the missing two-body transverse strength are entangled, and these data cannot separate them. Two further remarks are in order. Broadening the single-particle strength and attenuating the ejectile both lower the QE maximum, so the spreading widths of Table~\ref{tab:par} absorb part of the difference between the two columns. And an interior-norm attenuation factor removes flux, which is the appropriate object for exclusive knockout but not for an inclusive response that sums over all final states; to that extent the PWIA is also the more consistent baseline here. Indeed, if $\mathcal D$ is rescaled, orbital by orbital and at each $|\mathbf q|$, so that it leaves the energy-integrated one-body strength unchanged, the refit gives $\chi^2$/point $7.8$ and parameters that are practically those of the PWIA ($\eta_s=47.6$~MeV, $\eta_p=36.0$~MeV, $\Delta E_{\rm rem}=+8.4$~MeV, $M^2_{V\Delta}=1.134$~GeV$^2$). The PWIA--DWIA difference shown here should therefore not be read as a bound on the full inclusive final-state interaction.

\emph{Peak positions and widths.} The calculated QE maxima lie at $\omega=0.167$, $0.163$, $0.197$ and $0.240$~GeV, i.e., $25$--$27$~MeV above the free values $\omega_{\rm QE}$ of Table~\ref{tab:kin}, reflecting the removal energy. The $\Delta$ maxima lie at $0.480$, $0.480$, $0.510$ and $0.547$~GeV, $23$--$28$~MeV above $\omega_\Delta$: the resonance channel leaves the QE peak position untouched and appears where $W$ reaches the resonance region. The QE FWHM grows from $0.165$ to $0.189$~GeV between panels (a) and (d) and the $\Delta$ FWHM from $0.228$ to $0.248$~GeV; the $\Delta$ bump is the broader of the two because its width combines the intrinsic $\Delta\omega_\Gamma\simeq0.13$~GeV with Fermi broadening scaled by $|\mathbf q_\Delta|/|\mathbf q_{\rm QE}|\simeq1.2$. Compared with the data, the calculated QE maximum lies within $2$--$12$~MeV of the measured one (parabolic interpolation of the three highest points), i.e., within the $15$--$19$~MeV spacing of the data. In the resonance region of panels (a), (c) and (d), the calculated $\Delta$ maxima lie $32$--$43$~MeV above the energy transfers of the data points with the largest measured cross sections in that region, not above the largest measured energy transfers. As seen in Fig.~\ref{fig:xsec}, the data extend to energy transfers beyond the calculated maxima. Since the measured cross sections near the resonance maxima are relatively flat within the experimental uncertainties, these differences should not be interpreted as shifts relative to well-determined experimental peak positions. Panel (b) has no data in the resonance region.

\emph{Transverse character.} At these forward angles the QE peak is about half longitudinal, $f_L^{\rm QE}=0.43$--$0.54$, whereas the longitudinal fraction of the folded $\Delta$ cross section is $f_L^\Delta=(4.9$--$9.0)\times10^{-5}$ (Table~\ref{tab:kin}). The two statements to keep apart are the elementary ratio and the folded one: at the elementary level $R_L^\Delta/R_T^\Delta$ vanishes identically at $W=M_\Delta$ and reaches only $(1.2$--$1.5)\times10^{-3}$ at $W=1.38$~GeV, and the folded $f_L^\Delta$ at the $\Delta$ maximum is smaller still because the fold there is dominated by $W\simeq M_\Delta$, where $R_L^\Delta$ vanishes; the kinematical weights play no role, since $v_L/v_T=0.90$--$0.96$ at these kinematics. Neither is a truncation of the vertex; both follow from the exact vertex under MDD in the factorized fold. The relative size of the $\Delta$ bump is therefore a clean probe of the transverse response. The ratio of the $\Delta$ maximum to the QE maximum grows from $0.56$ and $0.54$ in panels (a) and (b) to $0.70$ in (c) and $0.90$ in (d), tracking the growth of the M1 strength with $Q^2$ relative to the charge response.

\emph{Fitting procedure and errors.} The fit proceeds in two stages, carried out identically for the PWIA and the DWIA. First, $\eta_s$, $\eta_p$, $\Delta E_{\rm rem}$ and $p'_{\rm min}$ are adjusted to the $63$ data points of the sub-threshold window, where the QE channel dominates; then, with these held fixed, $M^2_{V\Delta}$ alone is adjusted to the $27$ points of the resonance window. In both stages we minimize $\chi^2=\sum_i[(\sigma^{\rm th}_i-\sigma^{\exp}_i)/\delta\sigma_i]^2$ with the point-to-point errors $\delta\sigma_i$ quoted by the experiments, treated as uncorrelated; no covariance matrix is available for these data sets and none is assumed. The resulting $\chi^2$ per point is $7.7$ in the PWIA against $29.2$ in the DWIA in the sub-threshold window, and $4.0$ against $3.5$ in the resonance window (Table~\ref{tab:par}). In Fig.~\ref{fig:xsec} the DWIA accordingly lies somewhat further from the data than the PWIA in the QE region. This difference is the outcome of an unbiased fit: the two calculations are fitted to the same data points with the same free parameters, the same bounds and the same minimization, and nothing is adjusted in favor of either. In the resonance window the two are comparable, the attenuation of the DWIA being absorbed by the larger fitted $M^2_{V\Delta}$. Neither fit is statistically good, and the linear-propagation errors of the minimization would understate the true uncertainty. Two things are done about it. First, the quoted error on $M^2_{V\Delta}$ in Table~\ref{tab:par} is the propagated error multiplied by $\sqrt{\chi^2/{\rm dof}}$ of the corresponding fit, which raises it from $0.022$ to $0.045$~GeV$^2$; it should be read as a parameter range compatible with the present model, not as a statistical error. Second, the quoted experimental errors are point-to-point only. In the compilation of Ref.~\cite{Kowal:2023dcq} the overall normalization uncertainties adopted for these measurements are $10.0\%$ for Ref.~\cite{Bagdasaryan:1988hp} and $3.4\%$ for Ref.~\cite{Day:1993md}; since the resonance window contains only points from the former, the relevant figure is $10\%$. Repeating the resonance-window fit with all data shifted by a common $\pm10\%$ moves $M^2_{V\Delta}$ to $1.270$ and $1.015$~GeV$^2$, i.e., by $\pm0.13$~GeV$^2$. We therefore quote $M^2_{V\Delta}=1.14\pm0.05\,({\rm fit})\pm0.13\,({\rm norm})$~GeV$^2$, the second error dominating. The treatment of the final state moves it by a similar amount, to $1.27$~GeV$^2$ in the factorized DWIA (Table~\ref{tab:par}), which is a model dependence of this effective parameter and is not included in the quoted errors. The large $\chi^2$ per point reflects the deliberately restricted one-body baseline, which carries no two-body current and no free overall strength and is not expected to describe, at the level of $\chi^2\simeq1$, data whose point-to-point errors are a few percent (median $6.6\%$); our emphasis is therefore on the systematic structure of the residuals rather than on obtaining a statistically acceptable global fit.

\emph{Quasielastic region.} With every normalization fixed at its free-space value, the one-body baseline accounts for $90\%$, $97\%$, $94\%$ and $86\%$ of the measured cross section at the QE maximum of panels (a)--(d) ($84$, $89$, $87$ and $80\%$ in the DWIA); these are the ratios of calculation to data at the data point with the largest measured cross section. A residual deficit of this size and sign is what is expected from the transverse enhancement: since $f_L^{\rm QE}\simeq0.5$, the missing strength, if assigned entirely to the transverse response, corresponds to $R_T$ being a factor $1.07$--$1.30$ larger than the one-body value, consistent with the 2p2h analyses of Refs.~\cite{Carlson:2002,Megias:2016fjk}. No multiplicative QE strength parameter is fitted: once the common shape parameters $\eta_s$, $\eta_p$, $\Delta E_{\rm rem}$ and $p'_{\rm min}$ are fixed on the sub-threshold window, the height of the QE maximum is not independently normalized, and the nucleon form factors, the occupancies and the momentum distributions are all taken as given.

\emph{Dip region.} Unlike the sub-threshold and resonance windows of Table~\ref{tab:par}, which are defined in $W$ to determine the model parameters, the dip is not a fitted window; to provide a simple quantitative readout of the missing strength between the two peaks, we take a fixed representative interval $\omega\simeq0.25$--$0.40$~GeV (purely as a diagnostic summary; it does not define any fit, although it overlaps the fit windows: $2$, $2$, $3$ and $6$ of its $9$, $8$, $8$ and $8$ data points in panels (a)--(d) lie in the sub-threshold window, and one point of panel (a) in the resonance window). Over the data points in this interval, the calculation lies below the data by $44\%$, $42\%$, $39\%$ and $29\%$ in panels (a)--(d) ($54$, $56$, $49$ and $38\%$ in the DWIA), defined from the mean ratio of calculation to data; the smaller percentage deficit in panel (d) partly reflects the upward shift of the spectrum with $|\mathbf q|$, which places the lower edge of this fixed $\omega$ interval just above the QE maximum of that panel ($0.240$~GeV), where the QE channel still contributes fully, rather than at the minimum. In this interval $W\simeq1.0$--$1.17$~GeV, i.e., around the pion threshold, where $A_\Delta$ is still small and the QE channel is falling off, so that both one-body contributions are small near the minimum between the two peaks. If the missing cross section is entirely assigned to the transverse response---as the scaling of $R_L$ suggests---the dip needs $R_T$ to be a factor $1.75$--$2.31$ above the one-body value [mean over the dip points of $(\sigma_{\rm exp}-\sigma_L)/\sigma_T$], against $1.07$--$1.30$ at the QE maximum. Under this assumption the required enhancement is substantially larger in the dip region than at the QE peak, an additional transverse strength of $75$--$131\%$ against $7$--$30\%$. A predominantly transverse excess concentrated in the dip is the signature of 2p2h MEC, which peak between the two quasi-free ridges because the effective target is a correlated pair~\cite{VanOrden:1981,DePace:2003,Megias:2016fjk}; nonresonant pion production adds to it above threshold. That not all of it is pion physics is visible in panel (d), whose dip window lies largely \emph{below} the pion threshold and where the calculation is nevertheless $29\%$ low: part of the deficit there is the correlated, high-removal-energy part of the spectral function, which the mean-field form of Eq.~\eqref{eq:fold} does not contain. Below the pion threshold the candidates are thus 2p2h MEC and this correlated tail, and above it nonresonant pion production in addition; the present one-body analysis quantifies their sum but cannot apportion it. In every panel the deficit is three to four and a half times the PWIA--DWIA difference: it is substantially larger than the variation induced by the factorized FSI prescription considered here, although more complete inclusive FSI effects cannot be excluded.

\emph{Resonance region and the $N\to\Delta$ form factor.} With the free-nucleon transition form factor, $M_{V\Delta}^2=0.71$~GeV$^2$, the resonance channel supplies only a fraction of the observed strength at the $\Delta$ maximum; describing the resonance window requires $M_{V\Delta}^2=1.136$~GeV$^2$ in the PWIA ($1.267$~GeV$^2$ in the DWIA), with the uncertainty discussed above. Since $R_T^\Delta\propto[C_3^V]^2$, this corresponds to an enhancement of the resonant strength over its free-space value by factors of $1.53$, $1.52$, $1.66$ and $1.81$ at the $Q^2_\Delta$ of panels (a)--(d); equivalently, the free-space transition form factor accounts for only $55$--$66\%$ of the effective resonance strength inferred in that window within the present one-body framework. The window contains data of panels (a), (c) and (d) only; the entry for panel (b) is the value of the fitted form factor at its $Q^2_\Delta$, not an independent observation. Because the vertex normalization is anchored to the photocouplings and the fold is normalization-tested, this factor cannot be absorbed into an overall strength factor multiplying $W^{\mu\nu}_\Delta$ without abandoning the free-space normalization on which the whole construction rests: it is a statement that a substantial fraction---about a third on the present numbers---of the effective resonance strength required in the $\Delta$ region on $\C$ is not supplied by free-space resonant $\pi N$ production. The natural candidates are nonresonant pion production, $\Delta$-mediated two-body currents, and the in-medium modification of the resonance~\cite{OsetSalcedo:1987}; a combined analysis with MAID-constrained transition form factors~\cite{Drechsel:2007if} and explicit MEC is needed to apportion them. Part of the excess need not be a nuclear effect: already on the free nucleon the $\Delta$ region contains nonresonant pion production, which interferes with the resonant amplitude because both feed the same $\pi N$ final state, and the present $\Delta$ channel contains neither the background nor the interference. What is established here is that resonant $\Delta$ excitation with the free-space transition form factor does not account for the strength observed in the resonance region; the origin of the remainder is not separated by the present analysis. We therefore quote $M_{V\Delta}^2$ as an effective parameter that measures this excess, not as a determination of the $N\to\Delta$ form factor.

The size of the excess depends on which free-space transition form factor it is measured against, and the parametrization of Ref.~\cite{Paschos:2004} used in Eq.~\eqref{eq:MDD} is not the most recent one. Two steps are needed to make that comparison. First, the Adler form factor $C_3^V$ and the Jones--Scadron $G_M^*$ do not have the same $Q^2$ dependence. Evaluating the vertex of Eq.~\eqref{eq:vertex} under MDD with explicit Rarita--Schwinger spinors, in the convention of Ref.~\cite{Pascalutsa:2007} where $A_{3/2}=-N\sqrt3\,G_M^*/2$ with $N=(e/2)[Q_+Q_-/2M_N^3]^{1/2}(M_N+M_\Delta)/Q_+$ and $Q_\pm^2=(M_\Delta\pm M_N)^2+Q^2$, we find
\begin{equation}
\frac{G_M^*(Q^2)}{G_M^*(0)}=\frac{C_3^V(Q^2)}{C_3^V(0)}\left[1+\frac{Q^2}{(M_N+M_\Delta)^2}\right],
\label{eq:GMconv}
\end{equation}
and the same calculation gives $G_M^*(0)=2.95$ against the standard value $3.0$, which checks the conversion at the photon point. Second, because $C_3^V$ depends only on the measured $Q^2$, which is fixed at each $\omega$, it factors out of the nuclear fold, so the $\Delta$ spectrum for any other transition form factor is the one shown multiplied pointwise by the square of the ratio of the corresponding $C_3^V$ shapes, obtained from Eq.~\eqref{eq:GMconv}. Imposing in this way the MAID2007 magnetic transition form factor~\cite{Drechsel:2007if}, which is given in the Ash convention, $G_{M,{\rm Ash}}^*(Q^2)/G_{M,{\rm Ash}}^*(0)=G_D(Q^2)\,(1+0.01\,Q^2/{\rm GeV}^2)\exp(-0.23\,Q^2/{\rm GeV}^2)$ with $G_D(Q^2)=(1+Q^2/0.71\,{\rm GeV}^2)^{-2}$ and $G_M^*=G_{M,{\rm Ash}}^*[1+Q^2/(M_N+M_\Delta)^2]^{1/2}$~\cite{Pascalutsa:2007}, normalized at the photon point where our normalization is already fixed by property (ii), changes the free-space fraction from $65$, $66$, $60$ and $55\%$ to $66$, $66$, $61$ and $56\%$ in panels (a)--(d). Combining the fit and normalization uncertainties quoted above, the free-space fraction lies between $49$ and $73\%$ for both parametrizations. The conclusion is therefore not an artifact of the Paschos parametrization: for both representative free-space parametrizations considered here, at least a quarter and more typically about a third of the effective resonance-region strength is missing from resonant $\Delta$ excitation alone. The dash-dotted curve in Fig.~\ref{fig:xsec} shows the free-space prediction directly; it uses Eq.~\eqref{eq:MDD} with $M^2_{V\Delta}=0.71$~GeV$^2$, for which Eq.~\eqref{eq:GMconv} plays no role because numerator and denominator are both $C_3^V$.

\emph{Sensitivity to the off-shell prescription and to the $\Delta$ line shape.} The factorized fold of Eq.~\eqref{eq:fold} is one choice among several. We have repeated the whole analysis, including both fits, with the covariant tensor of the moving on-shell nucleon, $w^{\mu\nu}=-W_1(g^{\mu\nu}-\bar q^\mu\bar q^\nu/\bar q^2)+W_2P^\mu P^\nu/M_N^2$ with $P=\bar p-(\bar p\!\cdot\!\bar q/\bar q^2)\,\bar q$, which conserves the current with respect to $\bar q$~\cite{deForest:1983}; $W_{1,2}$ are the structure functions of the free responses at $\bar Q^2=-\bar q^2$, and the form factors are kept at the measured $Q^2$. This is a hybrid prescription, with the kinematics of the tensor at $\bar q$ and the form factors at the physical momentum transfer, as is customary for currents of the de~Forest type; it is not unique, and it serves here to gauge the size of the off-shell ambiguity rather than to resolve it. The tensor satisfies $\bar q_\mu w^{\mu\nu}=0$ but not $q_\mu w^{\mu\nu}=0$. In this moving-nucleon prescription the longitudinal response is defined through the charge component of the elementary tensor, $R_L=w^{00}$; the contraction of Eq.~\eqref{eq:xsec} then imposes current conservation with respect to the physical momentum transfer when the longitudinal nuclear response is constructed, i.e., the third component of the current is eliminated in favor of the charge. With this choice the QE maximum changes by $+1.5$ to $+2.2\%$ at fixed parameters ($R_T$ by $+4.5$ to $+4.8\%$, $R_L$ by $-1.1$ to $-1.6\%$). After refitting, the one-body baseline accounts for $91$, $97$, $95$ and $87\%$ of the QE maximum and lies $46$, $44$, $40$ and $29\%$ below the data in the dip, with $\chi^2$/point $7.5$ in the sub-threshold window: the QE and dip results do not depend on this choice. If the longitudinal response is instead taken from $w^{33}$, which is not equivalent because $\bar q\neq q$, $R_L$ at the QE maximum drops by $18$--$25\%$ and the sub-threshold fit deteriorates to $\chi^2$/point $21$; this choice is disfavored by the data and is not considered further. The resonance region is more sensitive. Because $\bar Q^2>Q^2$, the transverse $\Delta$ response of the moving nucleon is $10$--$11\%$ larger than the factorized one, the fitted effective parameter drops to $M^2_{V\Delta}=1.03$~GeV$^2$, and the free-space fraction rises from $55$--$66\%$ to $61$--$71\%$; the longitudinal fraction of the $\Delta$ cross section becomes $f_L^\Delta\simeq1\%$, of order $\mathbf p^2/M_N^2$, instead of the $<10^{-4}$ of the factorized form. The line shape matters less. Varying the cutoff of the width from $\beta=0.2$~GeV to no cutoff, or taking a constant width, in all cases at fixed peak height of $A_\Delta$ and therefore at fixed photoabsorption peak, moves $\int dW^2A_\Delta$ between $0.83$ and $0.96$, the fitted $M^2_{V\Delta}$ between $1.07$ and $1.20$~GeV$^2$, and the free-space fraction by at most four percentage points; the PDG range of $\Gamma^0_\Delta$~\cite{PDG:2024} moves it by one point. Taken together, resonant $\Delta$ excitation with the free-space transition form factor accounts for between $55$ and $71\%$ of the effective resonance strength inferred in the resonance window ($49$--$80\%$ when the fit and normalization uncertainties are included), so that the missing effective resonance strength within the present one-body framework is about $30$--$45\%$ ($20$--$51\%$ when the same uncertainties are included), and the off-shell prescription is its largest identified model uncertainty. Because resonant and nonresonant amplitudes interfere, this number is not an additive reaction fraction of the measured cross section. The difference between the prescriptions reflects the intrinsic ambiguity of the off-shell current in the impulse approximation. The persistence of the missing strength under these prescriptions constitutes the relevant result of the present analysis.

\emph{Remaining shape discrepancies.} On the high-$\omega$ side of panels (c) and (d), where $W\simeq1.3$~GeV, the data remain flatter than the calculation, again pointing to nonresonant pion production and in-medium broadening of the $\Delta$~\cite{OsetSalcedo:1987}. The rise below the QE peak is well reproduced, but only with spreading widths of $\eta_s\simeq47$ and $\eta_p\simeq36$~MeV, larger than the spectroscopic widths of the $\C$ single-particle strength; these effective widths stand in for the correlated part of the spectral function, which the mean-field form of Eq.~\eqref{eq:fold} does not contain~\cite{Benhar:2008zz}. Replacing them by a realistic spectral function with a short-range-correlation tail is the obvious next refinement, and it would remove the one place where the present calculation still relies on effective parameters.

%------------------------------------------------------------
%  Summary
%------------------------------------------------------------
\textit{Summary.}---We have treated the $\Delta(1232)$ in inclusive electron--$\C$ scattering as an explicit $\gamma^*N\to\Delta\to\pi N$ channel, evaluated as a covariant Rarita--Schwinger trace and folded with the same KIDS nuclear input as the QE channel, with both channels normalization-tested against the free-nucleon Rosenbluth cross section and the free photoabsorption peak. Under MDD the longitudinal contribution of the resonance to the cross section is at most $1\%$ and its normalization reproduces the free photocouplings to within $6\%$, so no nuclear renormalization of the resonance is introduced. Without adjusting any overall strength, the QE+$\Delta$ baseline reproduces the position of the QE peak to within the spacing of the data points, the growth of the $\Delta$-to-QE ratio with $|\mathbf q|$, and $86$--$97\%$ of the cross section at the QE maximum. The two remaining deficits are localized and quantified: $29$--$44\%$ across the representative dip interval ($\omega\simeq0.25$--$0.40$~GeV, $W\simeq1.1$~GeV), and, in the resonance region, an effective resonance strength inferred within the one-body framework that exceeds free-space $\Delta$ excitation by a factor $1.5$--$1.8$ (the same with the MAID2007 magnetic transition form factor, and $1.4$--$1.6$ if the motion of the struck nucleon is kept in the elementary tensor). The fitted $M^2_{V\Delta}$ is an effective parameter that absorbs these missing contributions; it is not a determination of the $N\to\Delta$ transition form factor or of its modification in the medium. Both are predominantly associated with missing transverse strength---if the missing cross section is assigned entirely to the transverse response, the required enhancement of $R_T$ is substantially larger in the dip than under the QE peak---although neither can be called purely transverse: the correlated part of the spectral function contributes to the dip, and nonresonant pion production is not transverse in the strict sense. Both are substantially larger than the variations of the one-body baseline considered here, although more complete inclusive FSI effects cannot be excluded, and are of the size expected for 2p2h currents and nonresonant pion production, which the separated framework now quantifies in total rather than absorbing into fitted strengths; their individual contributions cannot be determined within it. The factorized DWIA, which for the $\Delta$ channel is only a rough estimate, enters these conclusions as a comparison only. The same framework provides a starting point for neutrino--nucleus scattering, where the axial $N\to\Delta$ form factors, the vector--axial interference and the isospin scaling of property (iii) must be added.

%------------------------------------------------------------
\begin{acknowledgments}
This work is supported by grants from the National Research Foundation of Korea (NRF), funded by the Korean government (MSIT) (RS-2026-25616630, RS-2025-16065906, RS-2026-25611774, RS-2025-16066382, and 2023R1A2C1003177).
\end{acknowledgments}
%------------------------------------------------------------


\begin{thebibliography}{99}
\bibitem{Benhar:2008zz}
O.~Benhar, D.~Day, and I.~Sick, Rev. Mod. Phys. \textbf{80}, 189 (2008).
\bibitem{Alvarez-Ruso:2018}
L.~Alvarez-Ruso \textit{et al.}, Prog. Part. Nucl. Phys. \textbf{100}, 1 (2018).
\bibitem{Rocco:2016}
N.~Rocco, A.~Lovato, and O.~Benhar, Phys. Rev. Lett. \textbf{116}, 192501 (2016).
\bibitem{Kim:2007}
K.~S.~Kim and L.~E.~Wright, Phys. Rev. C \textbf{76}, 044613 (2007).
\bibitem{Donnelly:1998xg}
T.~W.~Donnelly and I.~Sick, Phys. Rev. Lett. \textbf{82}, 3212 (1999).
\bibitem{Donnelly:1999sw}
T.~W.~Donnelly and I.~Sick, Phys. Rev. C \textbf{60}, 065502 (1999).
\bibitem{Maieron:2001it}
C.~Maieron, T.~W.~Donnelly, and I.~Sick, Phys. Rev. C \textbf{65}, 025502 (2002).
\bibitem{Carlson:2002}
J.~Carlson, J.~Jourdan, R.~Schiavilla, and I.~Sick, Phys. Rev. C \textbf{65}, 024002 (2002).
\bibitem{Bodek:2011}
A.~Bodek, H.~S.~Budd, and M.~E.~Christy, Eur. Phys. J. C \textbf{71}, 1726 (2011).
\bibitem{VanOrden:1981}
J.~W.~Van Orden and T.~W.~Donnelly, Ann. Phys. (N.Y.) \textbf{131}, 451 (1981).
\bibitem{DePace:2003}
A.~De Pace, M.~Nardi, W.~M.~Alberico, T.~W.~Donnelly, and A.~Molinari, Nucl. Phys. \textbf{A726}, 303 (2003).
\bibitem{Megias:2016fjk}
G.~D.~Megias, J.~E.~Amaro, M.~B.~Barbaro, J.~A.~Caballero, and T.~W.~Donnelly, Phys. Rev. D \textbf{94}, 013012 (2016).
\bibitem{Kim:2002}
K.~S.~Kim, M.~K.~Cheoun, S.~W.~Hong, and Y.~Chung, Eur. Phys. J. A \textbf{14}, 239 (2002).
\bibitem{Gil:2017KIDS}
H.~Gil, P.~Papakonstantinou, C.~H.~Hyun, T.-S.~Park, and Y.~Oh, Acta Phys. Pol. B \textbf{48}, 305 (2017).
\bibitem{Gil:2018KIDS}
H.~Gil, P.~Papakonstantinou, C.~H.~Hyun, and Y.~Oh, JPS Conf. Proc. \textbf{20}, 011041 (2018).
\bibitem{Gil:2021KIDS}
H.~Gil, C.~H.~Hyun, and K.~S.~Kim, Phys. Rev. C \textbf{104}, 044613 (2021).
\bibitem{deForest:1983}
T.~de Forest, Jr., Nucl. Phys. \textbf{A392}, 232 (1983).
\bibitem{Gil:2019KIDS}
H.~Gil, P.~Papakonstantinou, C.~H.~Hyun, and Y.~Oh, Phys. Rev. C \textbf{99}, 064319 (2019).
\bibitem{Kim:2021jkps}
K.~S.~Kim, C.~Y.~Ryu, W.~Y.~So, and S.~W.~Hong, J. Korean Phys. Soc. \textbf{78}, 188 (2021).
\bibitem{Gil:2022}
H.~Gil, C.~H.~Hyun, and K.~S.~Kim, Phys. Rev. C \textbf{105}, 024607 (2022).
\bibitem{Kelly:2004}
J.~J.~Kelly, Phys. Rev. C \textbf{70}, 068202 (2004).
\bibitem{LlewellynSmith:1972}
C.~H.~Llewellyn Smith, Phys. Rep. \textbf{3}, 261 (1972).
\bibitem{Paschos:2004}
E.~A.~Paschos, J.-Y.~Yu, and M.~Sakuda, Phys. Rev. D \textbf{69}, 014013 (2004).
\bibitem{Hernandez:2007}
E.~Hern\'andez, J.~Nieves, and M.~Valverde, Phys. Rev. D \textbf{76}, 033005 (2007).
\bibitem{DufnerTsai:1968}
A.~J.~Dufner and Y.~S.~Tsai, Phys. Rev. \textbf{168}, 1801 (1968).
\bibitem{Jones:1973qk}
H.~F.~Jones and M.~D.~Scadron, Ann. Phys. (N.Y.) \textbf{81}, 1 (1973).
\bibitem{PDG:2024}
S.~Navas \textit{et al.} (Particle Data Group), Phys. Rev. D \textbf{110}, 030001 (2024).
\bibitem{Pascalutsa:2007}
V.~Pascalutsa, M.~Vanderhaeghen, and S.~N.~Yang, Phys. Rep. \textbf{437}, 125 (2007).
\bibitem{Bagdasaryan:1988hp}
D.~S.~Bagdasaryan \textit{et al.}, Yerevan Physics Institute Report No.~YERPHI-1077-40-88 (1988); data taken from the Quasielastic Electron Nucleus Scattering Archive, O.~Benhar, D.~Day, and I.~Sick, arXiv:nucl-ex/0603032.
\bibitem{Day:1993md}
D.~B.~Day \textit{et al.}, Phys. Rev. C \textbf{48}, 1849 (1993).
\bibitem{Kowal:2023dcq}
B.~E.~Kowal, K.~M.~Graczyk, A.~M.~Ankowski, R.~D.~Banerjee, H.~Prasad, and J.~T.~Sobczyk, Phys. Rev. C \textbf{110}, 025501 (2024).
\bibitem{OsetSalcedo:1987}
E.~Oset and L.~L.~Salcedo, Nucl. Phys. \textbf{A468}, 631 (1987).
\bibitem{Drechsel:2007if}
D.~Drechsel, S.~S.~Kamalov, and L.~Tiator, Eur. Phys. J. A \textbf{34}, 69 (2007).
\end{thebibliography}
\end{document}